\documentclass[twocolumn]{aastex701}
\usepackage{adjustbox}
\usepackage{amsmath}

\usepackage{colortbl}
\usepackage{xspace}
\newcommand{\HST}{\textit{HST}\xspace}
\newcommand{\JWST}{\textit{JWST}\xspace}

\begin{document}

\title{The Host-mass Dependence of Star-forming Clump Age Gradients under Improved SED-fitting Assumptions at $0.5 \leq z \leq 3$}
\correspondingauthor{Niloofar Sharei}

\author[0009-0009-9776-6849]{Niloofar Sharei}
\affiliation{Physics and Astronomy Department, University of California, Riverside, 900 University Ave., Riverside, CA 92521, USA}
\email[show]{niloofar.sharei@email.ucr.edu}

\author[0000-0002-6219-5558]{Alexander de la Vega}
\affiliation{Physics and Astronomy Department, University of California, Riverside, 900 University Ave., Riverside, CA 92521, USA}
\email{alexandd@ucr.edu}

\author[0000-0002-4935-9511]{Brian Siana}
\affiliation{Physics and Astronomy Department, University of California, Riverside, 900 University Ave., Riverside, CA 92521, USA}
\email{brian.siana@ucr.edu}

\author[0000-0002-7064-5424]{Harry I. Teplitz}
\affiliation{
IPAC, Mail Code 314-6, California Institute of Technology, 1200 E. California Blvd., Pasadena, CA, 91125, USA}
\email{hit@ipac.caltech.edu}

\author[0000-0002-9946-4731]{Marc Rafelski}
\affiliation{Space Telescope Science Institute, 3700 San Martin Drive, Baltimore, MD 21218, USA}
\affiliation{Department of Physics and Astronomy, Johns Hopkins University, 3400 North Charles Street, Baltimore, MD 21218, USA}
\email{mrafelski@stsci.edu}

\author[0000-0001-9440-8872]{Norman A. Grogin}
\affiliation{Space Telescope Science Institute, 3700 San Martin Drive, Baltimore, MD 21218, USA}
\email{nagrogin@stsci.edu}

\author[0000-0002-8630-6435]{Anahita Alavi}
\affiliation{IPAC, Mail Code 314-6, California Institute of Technology, 1200 E. California Blvd., Pasadena, CA, 91125, USA}
\email{anahita@ipac.caltech.edu}

\author[0000-0002-9551-0534]{Emma Curtis-Lake}
\affiliation{Centre for Astrophysics Research, Department of Physics, Astronomy and Mathematics, University of Hertfordshire, Hatfield AL10 9AB, UK}
\email{e.curtis-lake@herts.ac.uk}

\author[0009-0008-4976-3216]{Faezeh Manesh}
\affiliation{Physics and Astronomy Department, University of California, Riverside, 900 University Ave., Riverside, CA 92521, USA}
\email{fakhl001@ucr.edu}

\author[0000-0001-7166-6035]{Vihang Mehta}
\affiliation{IPAC, Mail Code 314-6, California Institute of Technology, 1200 E. California Blvd., Pasadena, CA, 91125, USA}
\email{vmehta@ipac.caltech.edu}

\author[0000-0002-9373-3865]{Xin Wang}
\affiliation{School of Astronomy and Space Science, University of Chinese Academy of Sciences (UCAS), Beijing 100049, China}
\affiliation{National Astronomical Observatories, Chinese Academy of Sciences, Beijing 100101, China}
\affiliation{Institute for Frontiers in Astronomy and Astrophysics, Beijing Normal University, Beijing 102206, China}
\email{xwang@ucas.ac.cn}

\author[0000-0001-8156-6281]{Rogier A. Windhorst}
\affiliation{School of Earth and Space Exploration, Arizona State University,
Tempe, AZ 85287-6004, USA}
\email{Rogier.Windhorst@asu.edu}

\begin{abstract}

Kpc-scale star-forming clumps are common in galaxies at high redshift. They are thought to form in gas-rich, gravitationally unstable disks, and then either be disrupted by stellar feedback within a few tens of Myr or to survive and migrate toward the galaxy center. Measuring clump stellar age as a function of galactocentric radius can distinguish these outcomes, as migrating clumps should have negative age gradients, or be systematically older toward the center. Studies have found both negative and flat age gradients. The inferred ages are sensitive to assumptions in spectral energy distribution (SED) fits, most often consisting of a fixed dust attenuation law and uniform priors. Here we examine how the inferred gradients change when those assumptions are varied. Using \textsc{beagle}, we fit $2{,}541$ clump SEDs in $1{,}397$ CANDELS/GOODS-South galaxies at $0.5\le z\le3$ with more physically motivated priors on dust attenuation, star-formation history, age, and metallicity. This results in model colors that better trace observations and better SED fits. The clumps are older toward the host center under every set of priors. Under a fixed attenuation curve with uniform priors the clump age gradients show no dependence on host stellar mass. Under the improved priors, the gradients steepen with host mass and the scatter in clump ages at fixed radius increases, because the age--dust degeneracy no longer flattens the gradients in the dustiest, most massive hosts. Our results are consistent with both inward clump migration and inside-out disk growth. 

\end{abstract}

\keywords{Galaxy Formation (595) --- Galaxy Evolution (594) --- Star forming regions (1565) --- Galaxy structure (622) --- Spectral energy distribution (2129)}

\section{Introduction}
\label{sec:intro} %
Luminous, star-forming, kpc-sized clumps are a common feature of star-forming galaxies at high redshift. They have been observed in the rest-frame ultraviolet (UV) \citep[e.g.,][]{elmegreen2007,guo2013candels,murata2014evolution,guo2015clumpy,shibuya_morphologies_2016} and rest-frame optical imaging \citep[e.g.,][]{schreiber2011constraints} with the Hubble Space Telescope (\HST) and in rest-frame optical line emission with integral-field spectroscopy \citep[e.g.,][]{genzel2011}. \JWST has since extended the search to higher redshifts and lower masses, due to its greater sensitivity and resolution \citep[e.g.,][]{claeyssens2023star,sok2025,vegafraction}. 
Clumps identified in field galaxies with \HST have stellar masses of roughly $10^{7}$--$10^{9}\,M_\odot$ and sizes approaching a kpc \citep[e.g.,][]{elmegreen2007,guo2015clumpy, soto17,huertas2020stellar}. Observations of gravitationally lensed sources, and more recently \JWST imaging, reach source-plane resolutions of tens to hundreds of parsecs and resolve these structures into smaller and less massive units \citep[e.g.,][]{cava2018nature,claeyssens2025tracing},
so the clumps measured in field galaxies are best understood as complexes of star formation rather than as individual bound objects.

Clumps are found in galaxies identified as disks from both their structural properties and their kinematics, and are not associated exclusively with mergers \citep[e.g.,][]{elmegreen2007,genzel2011}. Such disks have high gas fractions and high intrinsic gas velocity dispersions \citep[e.g.,][]{tacconi2010,daddi2010}. Numerical simulations of such disks show that massive clumps form in situ through gravitational instability, with a Toomre length and mass that correspond approximately to the observed clump sizes and masses \citep[e.g.,][]{noguchi99,immeli2004,bournaud2007, dekel_formation_2009,ceverino2010}. In these simulations, clumps can lose angular momentum through mutual interactions and dynamical friction against the host disk, migrate toward the center, and coalesce into a young bulge over several disk dynamical times \citep{dekel_formation_2009, bournaud2014,dekel2022}.

A central uncertainty in this scenario is whether clumps survive the disruptive effects of stellar feedback long enough to migrate. Simulations in which feedback is strong disrupt clumps within a few tens of Myr, so that the disrupted material contributes to the thick disk rather than to the bulge \citep[e.g.,][]{genel2012,oklopcic2017,buck2017}. Simulations with weaker feedback produce clumps that remain bound for several hundred Myr and reach the center \citep[e.g.,][]{bournaud2014,mandelker2017giant}. The outcome depends on how star formation and stellar feedback are treated below the resolution limits. At intermediate feedback strengths, the population is mixed, with massive clumps surviving while low-mass clumps are disrupted \citep{mandelker2017giant}. Because clump mass scales with the mass of the disk, long-lived clumps are then expected to be more common in massive hosts, a trend recovered in simulations and in \HST imaging classified by a neural network trained on those simulations \citep{huertas2020stellar,ginzburg2021}. 
\citet{sok2025} reported supporting evidence from \JWST imaging, finding that the clump stellar mass function is flatter in more massive host galaxies, as expected if feedback preferentially disrupts low-mass clumps.

Characterizing the stellar populations of clumps as a function of galactocentric radius also provides a way to address this question. 
Clumps that are disrupted quickly are observed close to where they formed, so their ages need not vary systematically with galactocentric radius, whereas clumps that survive and migrate inward should be older toward the center. A radial age trend could also arise without migration if the disk itself grows inside-out.
\citet{schreiber2011constraints} reported older clumps at smaller radii in star-forming galaxies at $z\sim2$ and \citet{wuyts2012smooth} found clumps to be considerably less prominent in resolved stellar-mass maps than in the rest-frame UV. \citet{shibuya_morphologies_2016} found that clumps closer to the center are redder in rest-frame $U-V$, but only in massive galaxies, $\log(M_\star/M_\odot)\gtrsim11$.
\citet{guo2018clumpy} recovered the same trend over a wider range of host mass and found that the slope of this color gradient steepens with the stellar mass of the host galaxy at fixed redshift. They showed that the color gradient is due to a negative age gradient, a negative $E(B-V)$ gradient, and a positive specific star-formation-rate gradient acting together. Both \citet{schreiber2011constraints} and \citet{guo2018clumpy} read these gradients as consistent with inward migration. \citet{schreiber2011constraints} noted that their oldest clump has an age of more than ten disk dynamical times, long enough to have formed at larger radius and spiraled inward, and \citet{guo2018clumpy} measured inner-to-outer age differences of a few hundred Myr, the timescale migration predicts. However, a negative age gradient may be associated with multiple formation mechanisms. \citet{genel2012} also found such gradients in simulations where clumps are short-lived, due to the inside-out assembly of disks and the tracing of their radial age structures by clumps.

There is disagreement on the prevalence of negative age gradients. While some studies report a significant dependence of clump age on galactocentric distance \citep[e.g.,][]{schreiber2011constraints, soto17,guo2018clumpy,lenkicGiantStarformingComplexes2021,pop26}, others do not \citep[e.g.,][]{mehta2021investigating, claeyssens2025tracing}. Some of this variance in results likely arises from differences in sample selection, spatial resolution, and the rest-frame wavelength range sampled. Part of it might also arise from the assumptions adopted in the spectral energy distribution (SED) fits used to derive ages. Separating the contributions of age, attenuation, and star formation rate to the observed color gradient requires fitting the spectral energy distributions of the clumps. However, ages recovered from broadband photometry are degenerate with dust attenuation, since reddening and older stellar populations produce similar optical and near-infrared colors \citep[e.g.,][]{conroy2013, nagaraj2022,qin2022}.

In Bayesian fits to SEDs, the priors shape the inferred ages and attenuations wherever the photometry does not constrain this degeneracy.
Changes to priors often result in systematic changes in fit parameters of $\sim0.1$~dex in stellar mass, $\sim0.3$~dex in SFR, and $\sim0.3$~mag in $A_V$ \citep[e.g.,][]{theios2019,lower2020,pacifici2023}, comparable to the strengths of the gradients themselves. Studies of clumps have generally adopted a fixed \citet{calzetti1994dust} attenuation curve together with uniform priors on age, metallicity, and star-formation timescale \citep[e.g.,][]{wuyts2012smooth,guo2015clumpy, morishita_diversity_2015,guo2018clumpy,huertas2020stellar, mehta2021investigating,mehta2024uvcandels}.

\citet{de2025improved} examined this choice for star-forming galaxies over $0.4<z<1.5$, refitting the same photometry under a sequence of prior sets that run from traditional assumptions to physically motivated ones informed by studies based on spectroscopy. The inferred radial profiles depend on which set is adopted. The improved priors yield star-formation-rate and $A_V$ profiles that agree with spectroscopic measurements and with the expected dependence of $A_V$ on galaxy inclination, while the traditional priors do not.

In this paper, we study the effects of varying SED-fitting priors on clumps and their inferred age gradients. We identify clumps in the rest-frame near-UV images of star-forming galaxies at $0.5\le z\le3$, and fit each clump, together with the diffuse inter-clump light of its host, under five sets of priors following the sequence of \citet{de2025improved}. Each set differs from the previous one by a single change, so that the effect of each assumption can be isolated. 

This paper is organized as follows. Section~\ref{sec:select} describes the data sets used in this work, and Section~\ref{sec:density} the sample selection. Section~\ref{sec:obs} describes the clump identification, how photometry is performed on clumps, and how radial profiles of the diffuse light are measured. Section~\ref{sec:sedint} describes the SED modeling and Section~\ref{sec:fivesets} the five sets of priors and the fiducial set we adopt. Section~\ref{sec:agegrad} presents the age gradients, Section~\ref{sec:discussion} discusses their interpretation, and Section~\ref{sec:conclusions} summarizes our conclusions. We assume a flat $\Lambda$CDM cosmology with $H_0=70\,\mathrm{km\,s^{-1}\,Mpc^{-1}}$, $\Omega_{\rm m}=0.3$, and $\Omega_\Lambda=0.7$, and quote magnitudes in the AB system \citep{oke1983}.


\section{Data} \label{sec:select}
\subsection{Hubble Imaging}
We use multi-band \HST imaging of the Great Observatories Origins Deep Survey \citep[GOODS;][]{giav2004}-South field from the Cosmic Assembly Near-infrared Deep Extragalactic Legacy Survey \citep[CANDELS;][]{grogin2011, koekemoer2011candels} and the UVCANDELS survey \citep{wang2024ultraviolet}. We use images in the \HST/Advanced Camera for Surveys (ACS) F435W, F606W, F775W, and F850LP bandpasses, \HST/Wide Field Camera 3 (WFC3) F125W, F140W, and F160W bandpasses, and WFC3/UVIS (Ultraviolet and Visible) F275W bandpass. 
Mosaicked images in each bandpass were obtained from \cite{koekemoer2011candels}, and the F275W mosaic from \citet{wang2024ultraviolet}.
They are aligned to a consistent reference frame and drizzled to a unified pixel scale of $0\farcs06$ per pixel. To ensure consistent resolution across all bandpasses, we degraded the point spread function (PSF) of each mosaic to match the resolution of the F160W bandpass, using the PSF-matching kernels from \citet{skelton20143d}.

All photometry is corrected for foreground Galactic extinction using maps produced by \cite{schlegel1998maps} and recalibrated according to \cite{schlafly2011measuring}. The \(E(B-V)\) values are converted to \(A_V\) assuming \(R_V = 3.1\). Following this, the extinction correction for each filter is determined using the extinction curve from \cite{fitzpatrick1999correcting}.

\subsection{Redshifts}
We adopt photometric and spectroscopic redshifts compiled by \citet{kodra2023optimized}.
Their catalog combined the redshift probability distributions of several independent CANDELS photometric-redshift codes. We use their recommended photometric redshifts, which were measured with a hierarchical Bayesian technique. To verify that these redshifts are reliable for our sample, we compare them to the $N=2103$ secure spectroscopic redshifts in GOODS-South from the same compilation. We characterize the agreement with the normalized median absolute
deviation, $\sigma_{\rm NMAD}=1.48\,{\rm median}\big(|\Delta z-{\rm median}(\Delta z)|/(1+z_{\rm spec})\big)$, the median bias ${\rm median}\big(\Delta z/(1+z_{\rm spec})\big)$, and the outlier fraction with $|\Delta z|/(1+z_{\rm spec})>0.15$, where $\Delta z \equiv z_{\rm phot}-z_{\rm spec}$ \citep[see][for details]{dahlen13}. The redshifts from the compilation yield $\sigma_{\rm NMAD}=0.024$, a bias of $-0.006$, and an outlier fraction of $5.0\%$.
The photometric redshifts from that work were measured without F275W observations. To determine whether including this filter significantly affects photometric redshift estimates, we compare photometric redshifts from the UVCANDELS team \citep{mehta2024uvcandels} with the same spectroscopic redshifts mentioned above. This yields $\sigma_{\rm NMAD}=0.027$, a bias of $-0.007$, and an outlier fraction of $5.8\%$. The two catalogs are thus of comparable accuracy. We note that the \citet{kodra2023optimized} estimates are calibrated in part on these spectroscopic redshifts and are therefore mildly favored in this test. We adopt the \citet{kodra2023optimized} redshifts throughout.

\subsection{X-Ray Data}
To identify active galactic nuclei (AGN), we use the \textit{Chandra} Deep Field-South 7~Ms source catalog \citep{luo2016chandra}, which reaches a full-band (0.5--7~keV) flux limit of $\approx1.9\times10^{-17}\, \mathrm{erg\,s^{-1}\,cm^{-2}}$ over its central region. Galaxies detected in this catalog are flagged as AGN and removed during sample selection (Section~\ref{sec:density}).

This selection is incomplete for obscured and low-luminosity AGN, but because the inner $0.5\,R_{\rm e}$ of each galaxy is excluded from the clump search (Section~\ref{sec:identify}), an unidentified nucleus cannot be selected as a clump.

\section{Sample Selection} \label{sec:density}
\subsection{Parent Sample}
We begin with the multi-band \HST/CANDELS photometric catalog for GOODS-South \citep{guo2013candels}, comprising 34{,}930 sources, supplemented with UVCANDELS F275W photometry \citep{sun2024ultraviolet}.
This catalog was cross-matched, using a maximum separation of $0\farcs2$, with the redshift catalog of \citet{kodra2023optimized} and the F160W morphological catalog of \citet{van_der_wel_structural_2012}.

We first remove objects flagged as stars and artifacts. Stars were removed by selecting sources with Source Extractor \citep{bertin1996} stellarity index $\text{CLASS\_STAR}$ less than 0.78 \citep{boada2015}, and artifacts were excluded by requiring that the PhotFlag was set to zero. These cuts reduced the sample to 33,336 sources. We then removed sources with a counterpart in the \textit{Chandra} 7~Ms X-ray catalog \citep{luo2016chandra}, which are likely to host an active galactic nucleus, reducing the sample to 33{,}106 galaxies.
Next, we selected galaxies with redshifts between $0.5 \leq z \leq 3.0$. This is the range examined by most of the previous studies on clumpy galaxies \citep{guo2013candels,tadaki2013nature,murata2014evolution,guo2015clumpy,cava2018nature,guo2018clumpy,sok2022finite,martin2023uv}. This cut allows us to revisit those results under more physically motivated SED-fitting assumptions. It also ensures that the \HST bandpasses cover a broad range in rest-frame wavelength, from the UV to the optical. At $z=0.5$, this corresponds to a rest-frame wavelength range of approximately $2900$--$10300$~\AA, while at $z=3.0$, the range shifts to $\sim1100$--$3900$~\AA.

After this redshift cut, 23,956 galaxies remain in the sample. We divide the sample into three redshift bins, $0.5\le z<1$, $1\le z<2$, and $2\le z\le3$, which we use throughout the paper.
We further select galaxies with H-band magnitude $< 25$. This guarantees that the photometry has high signal-to-noise ratio (S/N).
This step reduced the sample size to 8,228 galaxies.

Following this, we required a projected axis ratio $> 0.5$ to exclude inclined objects, which could affect the analysis of clumpy galaxies' structure, leaving 7{,}641 galaxies. We then required a semimajor-axis effective radius $R_{\rm e} > 0\farcs2$ \citep{van_der_wel_structural_2012}, so that galaxies are sufficiently resolved for clumps to be identified, leaving 5{,}254 galaxies. Both cuts follow \citet{guo2015clumpy, shibuya_morphologies_2016, sattari_fraction_2023}.

Next, we required each galaxy to be observed in the bandpasses sampling the rest-frame far-ultraviolet ($\sim1500$~\AA) and near-ultraviolet ($\sim2800$~\AA) at its redshift: WFC3/F275W and ACS/F435W for $0.5 \leq z < 1$, ACS/F435W and ACS/F606W for $1 \leq z < 2$, and ACS/F606W and ACS/F775W for $2 \leq z \leq 3$.
The far-UV anchors the SED fitting (Section~\ref{sec:sedint}), and clumps are identified in the near-UV (Section~\ref{sec:obs}). Galaxies lacking either were excluded, reducing the sample to 3{,}588 galaxies.

Finally, we restricted the sample to galaxies with well-constrained redshifts. Following \citet[][see their Sec.~3.1]{de2025improved}, we characterize each redshift by the width of its photometric posterior, $\Delta z = z_{84} - z_{16}$ (the difference between the 84th and 16th percentiles), and fit a Gaussian to the bulk of the distribution, where $\Delta z < 0.2 $. The fit has a mean of $\mu=0.077$ and a standard deviation of $\sigma=0.033$, and we exclude galaxies with widths more than $3\sigma$ above the mean, $\Delta z > 0.176$. The excluded galaxies span the same range of stellar mass and star formation rate as those retained, based on the CANDELS measurements of \citet{santini2015}, so this cut does not bias the sample.

\begin{figure*}[t!]
    \centering
    \includegraphics[width=\textwidth]{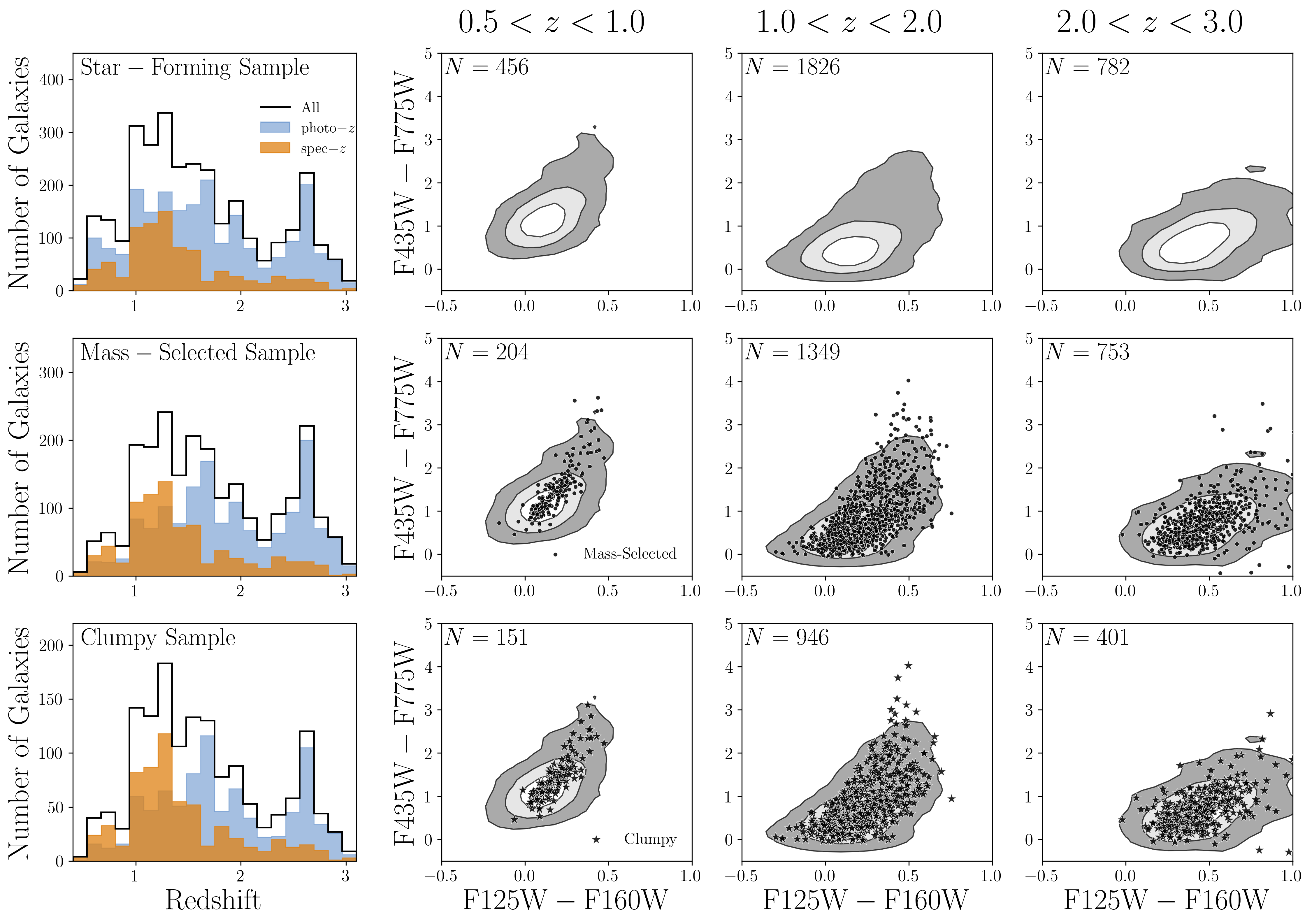}
    \caption{Redshift and rest-frame color distributions of the samples, in three redshift bins. \textit{Top row:} the star-forming sample, showing the redshift distribution (left; spectroscopic and photometric redshifts stacked) and rest-frame $\mathrm{F435W}-\mathrm{F775W}$ versus $\mathrm{F125W}-\mathrm{F160W}$ colors. In every color--color panel, the contours trace the number density of the full star-forming sample, smoothed with a Gaussian kernel of width one bin ($0.08$ and $0.12$~mag in $\mathrm{F435W}-\mathrm{F775W}$ and $\mathrm{F125W}-\mathrm{F160W}$, respectively). The number densities are normalized to their peaks, and contours are drawn at 0.02, 0.16, and 0.5 of the peak densities. \textit{Middle row:} the mass-selected subsample, overplotted as black points on the same contours. \textit{Bottom row:} the clumpy subsample selected from the mass-selected galaxies, overplotted as black stars on the same contours. The mass-selected galaxies are slightly redder than the average star-forming galaxy, consistent with more massive systems having older stellar populations and/or higher dust content. The clumpy subsample is similar in color to the mass-selected subsample.}
    \label{fig:sample}
\end{figure*}
We then isolated star-forming galaxies with the rest-frame $UVJ$ diagram \citep[introduced by][]{williams2009detection} and adopt the color selection criteria from \citet{whitaker2011}. This yields the final star-forming sample of 3{,}064 galaxies used throughout this work (top row of Figure~\ref{fig:sample}).

\subsection{Mass-selected Sample}
\label{sec:massselect}
We apply a stellar-mass floor to focus on galaxies massive enough to host giant clumps and to avoid the unreliable masses of faint, low-mass systems and to follow previous clump studies that applied similar cuts in mass \citep{guo2015clumpy, guo2018clumpy, huertas2020stellar}.

Host stellar masses are taken from the SED fits of Section~\ref{sec:sedint}, which we perform under five distinct sets of assumptions (Section~\ref{sec:fivesets}). So that the selection is not tied to any single prior choice, a galaxy is admitted if its inferred mass reaches $\log(M_\star/M_\odot)\ge 9$ in at least one of the five sets. This threshold is met by 2{,}306 of the 3{,}064 star-forming galaxies, which we refer to as the ``mass-selected sample'' (middle row of Figure~\ref{fig:sample}).

\subsection{Clump-selected Sample}
\label{sec:clumpselect}
We next run the clump-identification procedure described in Section~\ref{sec:identify} on every galaxy in the mass-selected sample. A galaxy is a \emph{clump host} if at least one of its candidate clumps passes the detection criteria.

This produces 1{,}498 clump hosts containing 2{,}741 clumps in total, which form the parent clump sample for the remainder of the paper. In rest-frame color, the clumpy subsample closely follows the mass-selected galaxies (bottom row of Figure~\ref{fig:sample}).

\subsection{Visual Inspection}
\label{sec:visinspect}

To measure radial profiles of the host galaxies free of contamination from neighboring sources, we visually examined the multi-band cutouts of all 1{,}498 clump hosts, following \citet[][their Section~3.2.1]{de2025improved}. A galaxy was rejected if it showed clear signs of a major merger, such as multiple or off-center nuclei, or a disturbed morphology close to a projected neighbor. In a major merger, the galaxy center, and therefore the galactocentric radius of each clump, cannot be defined reliably.

We also rejected galaxies whose light profile was contaminated by a close neighbor, or if its imaging was affected by artifacts or diffraction spikes from a bright star. This removed 101 hosts (200 clumps), leaving 1{,}397 hosts and 2{,}541 clumps. Rejected galaxies cover the same stellar masses and redshifts as those we keep, so removing them does not change our results.

\section{Photometry of Clumps and Host Galaxies} \label{sec:obs} %
\subsection{Clump Identification}
\label{sec:identify}

We identify clumps in the rest-frame near-ultraviolet as compact sources that remain after subtracting the smooth, large-scale light of the host galaxy, following the detection technique and selection criteria of earlier clump
studies \citep{murata2014evolution,guo2015clumpy,shibuya_morphologies_2016, soto17,guo2018clumpy,martin2023uv}.
Because clumps are thought to trace ongoing star formation, we detect them in the bandpass sampling the rest-frame near-UV($\sim2800$~\AA) at each galaxy's redshift: ACS/F435W for $0.5 \leq z < 1$, ACS/F606W for $1 \leq z < 2$, and ACS/F775W for $2 \leq z \leq 3$. 

\begin{figure*}[t!]
    \centering
    \includegraphics[width=\textwidth]{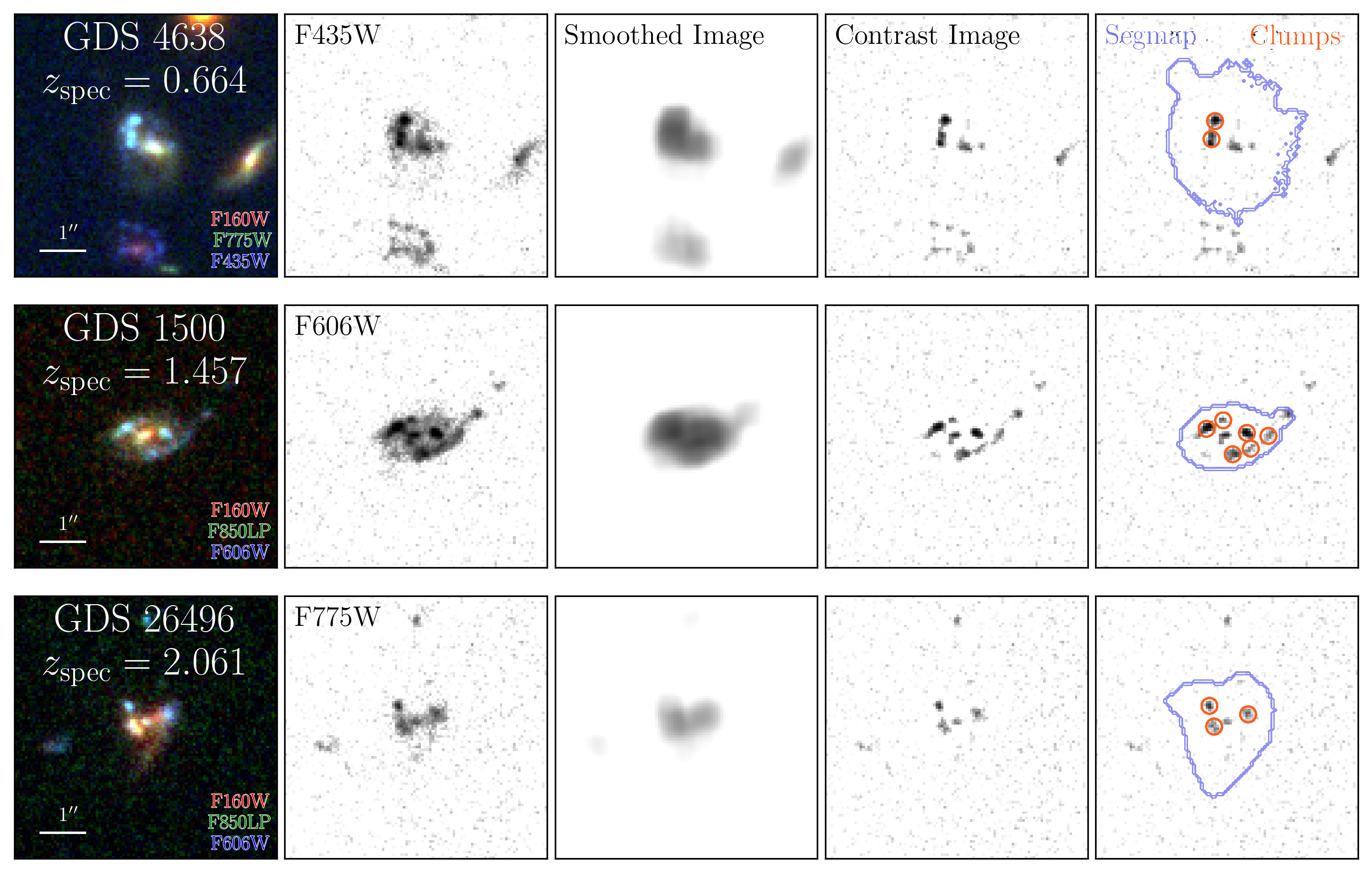}
    \caption{Illustration of the clump-detection procedure for three galaxies spanning the sample redshift range. In each row, from left to right: an RGB Image; the rest-frame near-UV image used for detection (bandpass labeled); the boxcar-smoothed model of the diffuse light; the contrast image (original minus smoothed) in which clumps are detected; and the same contrast image with the detected clumps(orange) and segmentation map of the host (purple) overlaid.}
    \label{fig:clump_detection}
\end{figure*}

Our procedure is as follows. First, we create a cutout of each galaxy in the rest-frame near-UV bandpass. We model the smooth, diffuse light by convolving the cutout with a boxcar filter of width $0\farcs6$ (10 pixels). The smoothed image is subtracted to form a contrast image, in which the diffuse component is largely removed and compact substructure stands out. Sources are identified in the contrast image with \texttt{photutils} \citep{bradley_astropy_photutils_2022}. We adopt a $2\sigma$ detection threshold, requiring at least five contiguous pixels above it, and separate blended detections with \texttt{deblend\_sources}. The threshold is set from the background dispersion, measured with $3\sigma$ clipping to exclude source pixels. A candidate is retained as a clump if its integrated signal-to-noise ratio, measured on the original image, is $\geq 3$ and its projected galactocentric distance is more than $0.5$ times the host galaxy's effective radius $R_{\rm e}$ (i.e., we keep off-center clumps across the star-forming disk while excluding the inner regions) and falls within the galaxy's segmentation map.
Figure~\ref{fig:clump_detection} illustrates each step of this procedure for three representative galaxies.

Finally, we keep only clumps that contribute at least 3\% of the galaxy's total rest-frame NUV flux. This limit is adopted from \citet{guo2018clumpy}. It is less restrictive than the 8\% threshold used to define robust clumps in \citet{guo2015clumpy} and admits fainter clumps while staying above the level at which spurious background peaks become common. 

\subsection{Clump Aperture Photometry}
\label{sec:clumpapt}

We measure clump fluxes with aperture photometry, following \citet{guo2015clumpy,guo2018clumpy,martin2023uv}. Photometry is performed on the PSF-matched mosaics (Section~\ref{sec:select}), which share a common F160W resolution across all eight \HST bandpasses. For each clump we place a circular aperture of radius $0\farcs18$ (3 pixels) and estimate the local diffuse galaxy light from a concentric annulus of radii $0\farcs24$–$0\farcs36$ (4--6 pixels), scaling the mean annulus surface brightness to the aperture area before subtracting it. To avoid contamination from neighboring substructure, all other clumps in the same galaxy are masked with $0\farcs24$ (4-pixel) apertures.
A fixed aperture recovers only the core of a source, so we correct the measured fluxes to total. Because clumps may be approximated as point sources in \HST imaging \citep{guo2015clumpy,shibuya_morphologies_2016},
we adopt a single point-source aperture correction of $1.74$ in all bands, which corresponds to that of the F160W PSF measured within a circular aperture of radius 3 pixels.

\subsection{Radial Profiles of the Diffuse Light}
\label{sec:diffuse}
Radial flux profiles of the diffuse, inter-clump light are measured following \citet[][see their Section~4 for details]{de2025improved}. For each galaxy in the clumpy sample we measure azimuthally averaged radial flux profiles in all eight \HST bandpasses on the PSF-matched mosaics, in concentric elliptical annuli of fixed shape. The ellipse center, axis ratio, and position angle are adopted from the F160W structural catalog \citep{guo2013candels}, where they were measured with \textsc{Source Extractor} \citep{bertin1996}, and held constant with radius. All clumps are masked beforehand with circular apertures of radius $0\farcs24$ (4 pixels) so that the profiles trace only the diffuse component.

Elliptical annuli are generated with \texttt{photutils} \citep{bradley_astropy_photutils_2022} with a fixed width of two pixels ($0\farcs12$). This is chosen to exceed the PSF half-width at half maximum ($\approx1.5$ pixels) while retaining high spatial resolution. Over our redshift range ($0.5\le z\le3$), two pixels span $\sim0.75$--$1.04$~kpc. The radius of each annulus is defined to be its midpoint. Each profile is measured outward to the radius where the signal-to-noise ratio first falls below $3$ in two bandpasses. To keep the mass-to-light ratio constrained at all radii, we impose a stricter limit in the reddest rest-frame band \citep{bell2001,taylor2011}, requiring S/N~$\geq5$ in an annulus in F125W for $z\le1.7$ and in F160W for $z>1.7$. Finally, for galaxies whose profiles are contaminated by a neighbor (per visual inspection), indicated by a clear upturn (``bump'') in the surface brightness profiles, we truncate the profile at the first local minimum interior to the bump.

\subsubsection{Uncertainties}
Following \citet{de2025improved}, we assign each annulus a flux uncertainty by combining three noise terms in quadrature: the background-subtraction error, the noise recorded in the inverse-variance weight maps, and the Poisson noise of the galaxy itself. The first is estimated with the empty-aperture technique \citep{Labbe2003,wuyts2008,whitaker2011,skelton20143d}. After
noise-equalizing each mosaic (multiplying the science image by $\sqrt{\mathrm{weight}}$), we place $\sim2000$ non-overlapping circular apertures on blank sky, avoiding sources and image edges, and measure the distribution of the enclosed fluxes.
The normalized median absolute deviation of the enclosed fluxes, $\sigma_{\mathrm{NMAD}} = 1.48\,{\rm median}\big(|f - {\rm median}(f)|\big)$, is recorded for each aperture radius over a range of radii. $\sigma_{\mathrm{NMAD}}$ as a function of aperture area $A$ (in pixels) is fit with a power law,
\begin{equation}
\sigma_{\mathrm{NMAD}}(A) = \alpha\,\big(\sqrt{A}\,\big)^{\beta}.
\end{equation}

For a given annulus, its background-subtraction error is calculated using the above equation and converted to science-image units by dividing by the mean $\sqrt{\mathrm{weight}}$ within the annulus. For the seven CANDELS bandpasses we adopt the power-law coefficients and exponents of \citet[][their Table~1]{de2025improved}. F275W was not included in their calibration and we therefore measured its coefficient on the UVCANDELS F275W mosaic with the same procedure. We obtain $\alpha\simeq0.43$, consistent with the F435W value ($\alpha=0.42$), which we adopt for F275W.

The weight-map term is obtained by inverting the weight image to a variance map and summing the per-pixel variances over the annulus. It captures read noise, dark current, flat-fielding residuals, and sky Poisson noise \citep{caser2000,koekemoer2011candels}. 
The galaxy Poisson noise term is computed from a per-pixel Poisson-noise image, $\sigma_{\mathrm{P}} = \sqrt{f\,t_{\mathrm{exp}}}\,/\,t_{\mathrm{exp}}$, where $f$ is the science flux and $t_{\mathrm{exp}}$ the exposure time. In each annulus the noise is the square root of the sum of $\sigma_{\mathrm{P}}^{2}$ over the enclosed pixels.

Background subtraction dominates the error budget at most radii, whereas the galaxy Poisson noise is significant only in
the bright centers. Finally, a $5\%$ systematic floor is added to every flux to account for zero-point uncertainties and template mismatches in the SED fits \citep{dahlen13,skelton20143d}.


\section{SED Modeling of Clumps and Hosts}
\label{sec:sedint}
\subsection{Model and Fitting Procedure}

We derive the physical properties of the clumps and of their host galaxies by fitting their multi-band photometry with the Bayesian SED-fitting code \textsc{beagle} \citep[BayEsian Analysis of GaLaxy sEds,][]{chevallard2016modelling}. 

For each clump, we fit the eight-band aperture photometry described in Section~\ref{sec:clumpapt}. For their hosts, we fit the spatially integrated photometry as well as the diffuse flux measured in elliptical annuli (Section~\ref{sec:diffuse}), which results in radial profiles of stellar mass, star-formation rate, age, and dust attenuation.

\textsc{beagle} constructs galaxy SEDs by combining, in a physically consistent way, the light from stars and from the gas they photoionize. Stellar emission is given by the latest version of the \citet{bruzual2003stellar} population synthesis models. Nebular emission is given by the photoionization calculations of \citet{gutkin16}, which passed the stellar ionizing radiation through \textsc{cloudy} \citep{ferland20132013} to predict the nebular continuum and emission lines self-consistently with the stellar spectrum. We assume a \citet{chabrier2003} initial mass function, a delayed-$\tau$ star-formation history, and a single metallicity per fit, shared by the stars and the nebular gas. Star-formation rates are averaged over the past 100~Myr. The ingredients above are held fixed for every fit. 

What we vary are the priors on dust attenuation, star-formation timescale, age, and metallicity, which are the focus of this paper and make up the five sets of assumptions described in Section~\ref{sec:fivesets}. The shape of the attenuation curve is set by the \citet{calzetti1994dust} curve in Set~1 and in Sets~2--5, by the two-component prescription of \citet{2000ApJ...539..718C}, in which starlight is attenuated separately by the stellar birth clouds and by the diffuse interstellar medium, with the diffuse slope following \citet{chevallard2013insights} relations.

\textsc{beagle} is a Bayesian tool and samples the posterior with the \textsc{MultiNest} nested-sampling algorithm \citep{feroz2009multinest}. It explores the parameter space efficiently even where it is multimodal and, as a by-product, returns the Bayesian evidence we later use to compare the prior sets (Section~\ref{sec:priors}). For each physical parameter, we adopt the median of its marginalized posterior as the optimal value and the 16th--84th percentile range as its uncertainty.

\subsection{The Role of Priors}
\label{sec:priorrole}

In a Bayesian framework, the prior is part of the model. When combined with the likelihood, it determines the posterior. When the photometry does not strongly constrain the models, the prior can shape the inferred stellar masses, ages, star-formation rates, and attenuations \citep[e.g.,][]{curtis2013ages, pacifici2015importance}.
A prior that is too narrow pulls the posterior toward a limited region of parameter space, while an overly broad prior admits degenerate solutions that the photometry cannot separate \citep{curtis2013ages,curtis2021modelling}. 

Following \citet{de2025improved}, we fit every clump and host under five sets of priors that range from the assumptions conventional in clump studies to more physically motivated ones (Section~\ref{sec:fivesets}). We then examine these priors in two ways: a prior-predictive check that compares the colors of models drawn from each prior against the observed clump colors (Section~\ref{sec:fivesets}), and a comparison of their Bayesian evidence (Section~\ref{sec:priors}).
 

\section{Five Sets of SED-fitting Priors}
\label{sec:fivesets}
We study the effects of varying five sets of priors on the physical properties of clumps. Each set differs from the previous one by a single change, so that the effect of each change can be isolated. Table~\ref{tab:priors} lists the five sets. The sequence starts from the priors most commonly adopted in clump SED studies and moves toward more physically motivated ones. It is adopted from the set of priors developed by \citet{de2025improved}, with minor changes, and is applied to clumps and to the diffuse inter-clump light of their hosts. 

In brief, Set~1 uses the priors typical of earlier studies on clumps: uniform priors on all fitted parameters and a single, fixed attenuation curve. Set~2 replaces the fixed attenuation curve with a flexible law whose slope varies with optical depth. Set~3 adds an exponentially declining prior on the dust attenuation, reflecting the observed scarcity of heavily obscured systems. Sets~4 and 5 then relax the remaining uniform priors, introducing broad Gaussian priors on the logarithms of the star-formation timescale (Set~4) and stellar age and metallicity (Set~5). Applied in this order, the most significant changes are due to varying the priors on dust attenuation (Section~\ref{sec:clumpprops}).

Each change is recommended by earlier work, and the sets were fixed before any fits were run. 
The fifth set is adopted for two reasons. First, \citet{de2025improved} showed that these priors yield radial profiles of star formation rate and $A_V$ that agree the best with measurements from spectroscopy, and $A_V$ profiles that vary with galaxy inclination as expected. The priors of Set~1 fail both tests. Second, our sample overlaps with the one studied in that work. Both are drawn from star-forming galaxies in CANDELS/GOODS-South, so those results apply directly to the galaxies studied here. We adopt it as our fiducial set for the rest of the paper. As we show below, priors that are not physically motivated bias the inferred ages and dust attenuations in specific ways.

Across all five sets, the \citet{chabrier2003} initial mass function, the \citet{bruzual2003stellar} stellar population models with \citet{gutkin16} nebular emission, the delayed-$\tau$ star-formation history, a uniform prior on the stellar mass, $\log(M_\star/M_\odot)\in[5,13]$, and the range on the log of the maximum stellar age in yr, $[7,t_{\rm U}]$, are held fixed. Only the priors on dust attenuation, the star-formation timescale, age, and metallicity change between the sets. We first describe the comparison of the sets and then describe each one in turn below.

\begin{deluxetable*}{l ccccc}[t!]
\tablecaption{Priors Defining the Five SED-fitting Assumption Sets\label{tab:priors}}
\tablewidth{0pt}
\tablehead{
\colhead{Parameter} & \colhead{Set 1} & \colhead{Set 2} & \colhead{Set 3} & \colhead{Set 4} & \colhead{Set 5}
}
\startdata
\sidehead{\textit{Dust attenuation}}
Attenuation curve        & C94\tablenotemark{a} & \textbf{CCWW13}\tablenotemark{b} & CCWW13 & CCWW13 & CCWW13 \\
$\hat{\tau}_V$           & $\mathcal{U}[0,4]$ & \textbf{\boldmath$\mathcal{U}[0,6]$} & \textbf{\boldmath$\propto e^{-\hat{\tau}_V}$ on $[0,6]$} & $\propto e^{-\hat{\tau}_V}$ on $[0,6]$ & $\propto e^{-\hat{\tau}_V}$ on $[0,6]$\\
$\mu$ (ISM fraction)     & \nodata & \textbf{\boldmath$\mathcal{U}[0.1,0.7]$} & \textbf{\boldmath$\mathcal{U}[0.1,1]$} & $\mathcal{U}[0.1,1]$ & $\mathcal{U}[0.1,1]$ \\
\sidehead{\textit{Star-formation history}}
Form                     & delayed-$\tau$ & delayed-$\tau$ & delayed-$\tau$ & delayed-$\tau$ & delayed-$\tau$ \\
$\log(\tau/\mathrm{yr})$ & $\mathcal{U}[7,10]$ & $\mathcal{U}[7,10]$ & $\mathcal{U}[7,10]$ & \textbf{\boldmath$\mathcal{N}(9,1)$ on $[7,10]$}& $\mathcal{N}(9,1)$ on $[7,10]$ \\
\sidehead{\textit{Stellar age \& metallicity}}
$\log(\mathrm{Age}/\mathrm{yr})$ & $\mathcal{U}[7,t_{\rm U}]$ & $\mathcal{U}[7,t_{\rm U}]$ & $\mathcal{U}[7,t_{\rm U}]$ & $\mathcal{U}[7,t_{\rm U}]$ & \textbf{\boldmath$\mathcal{N}(9,1)$ on $[7,t_{\rm U}]$} \\
$\log(Z_\star/Z_\odot)$  & $\mathcal{U}[-1,0.5]$ & $\mathcal{U}[-1,0.5]$ & $\mathcal{U}[-1,0.5]$ & $\mathcal{U}[-1,0.5]$ & \textbf{\boldmath$\mathcal{N}(-0.6,0.8)$ on $[-1,0.5]$} \\
\enddata
\tablecomments{Each cell gives the prior on that parameter; \textbf{bold} cells mark the prior that changes relative to the set immediately to its left. $\mathcal{U}[a,b]$ is uniform on $[a,b]$; $\mathcal{N}(\mu,\sigma)$ is a Gaussian of mean $\mu$ and standard deviation $\sigma$ truncated to the range shown;
$t_{\rm U}$ is the age of the Universe at the source redshift. Held fixed across all five sets: a \citet{chabrier2003} IMF, the \citet{bruzual2003stellar} stellar population synthesis models with \citet{gutkin16} nebular emission, and a uniform prior on $\log(M_\star/M_\odot)\in[5,13]$. The sequence of prior modifications follows \citet{de2025improved}.}
\tablenotetext{a}{Starburst attenuation curve of \citet{calzetti1994dust}.}
\tablenotetext{b}{Two-component \citet{2000ApJ...539..718C} dust with the \citet{chevallard2013insights} optical-depth--dependent slope (their Eqs.~7--11).}
\end{deluxetable*}

\subsection{Comparing the Priors}
\label{sec:priors}

We compare the five sets in two ways. The first is a prior-predictive check. Following \citet{de2025improved}, we compare the colors of models drawn from each prior set with those of the observed clumps (Figure~\ref{fig:modelcolor}) and compute the fraction of model clumps whose colors fall within the rectangle that encloses $90\%$ of the observed clumps in color--color space. The rectangle limits change with redshift and are given in the caption (Figure~\ref{fig:modelcolor}).

The second is the Bayesian evidence, the integral of the likelihood over the prior. A set is preferred over another if it has a higher evidence. This has been done in earlier works to discriminate between various choices of priors in SED fitting \citep[e.g.,][]{salmon2016breaking,estrada2019clear,han2019comprehensive,lawler2021detecting,suess22,de2025improved}.
We extend it to clumps, evaluating the evidence for the clumps, for the diffuse inter-clump light of their hosts, and for the integrated light of the hosts themselves. For each object we compute $2\ln(\mathrm{BF}_{5i})$, twice the logarithm of the ratio of the evidence under Set~5 to that under Set~$i$. Positive values favor Set~5. We adopt the \citet{kass1995bayes} scale, which grades the preference as weak, positive, strong, or very strong, with the corresponding bands shown in Figure~\ref{fig:bayes}.

\subsection{Set 1: Uniform Priors and a Fixed Dust Law}
Set~1 reproduces the assumptions most often made when fitting clump SEDs. These are a single, fixed attenuation curve and uniform priors on every fitted parameter \citep[e.g.,][]{wuyts2012smooth, guo2015clumpy, guo2018clumpy, huertas2020stellar, mehta2021investigating, mehta2024uvcandels, claeyssens2025tracing,kalita2026scales}. We adopt the \citet{calzetti1994dust} attenuation curve and let the rest-frame $V$-band optical depth vary uniformly over $\hat{\tau}_V\in[0,4]$. This set serves as the baseline against which the more physically motivated priors of Sets~2--5 are compared.

\begin{figure*}[t!]
\centering
\includegraphics[width=\textwidth]{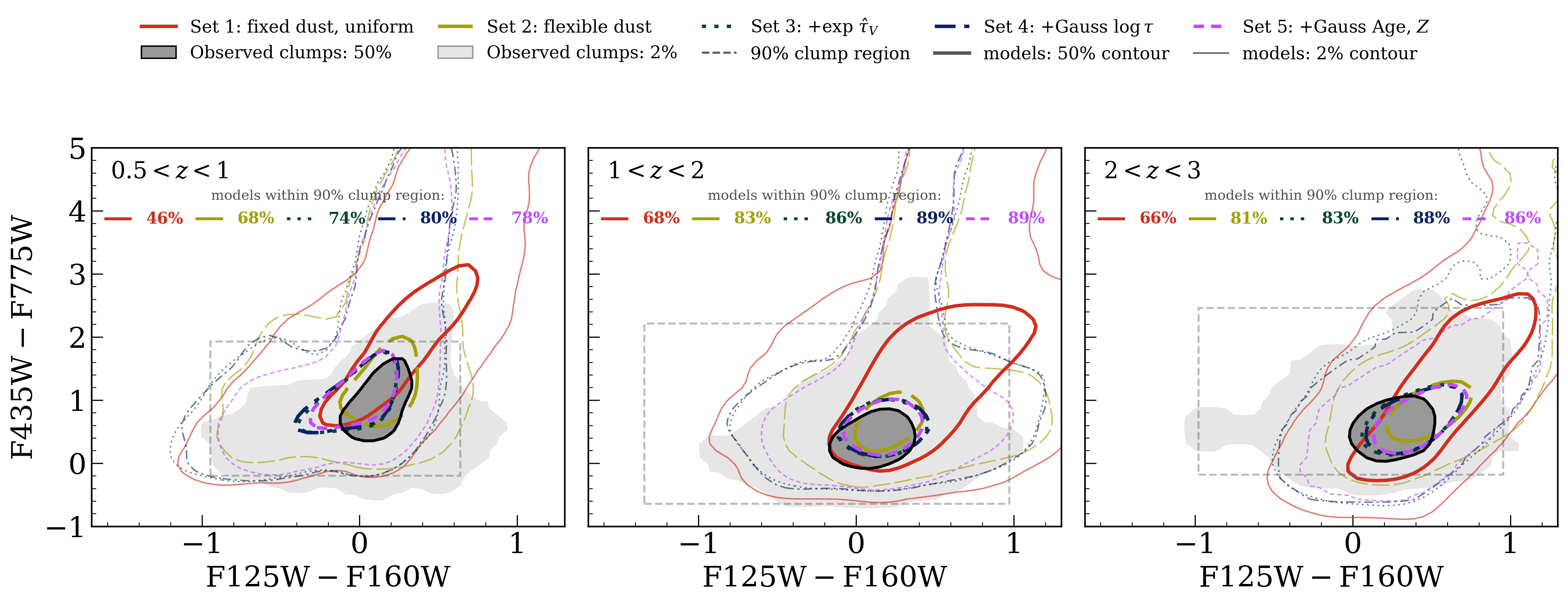}
\caption{Model colors tracing observations more closely as the SED-fitting priors are improved, in three redshift bins. Colors of observed clumps are shown as filled gray regions, the darker marking 50\% and the lighter 2\%, with the 50\% contour outlined in black. For each prior set, the thick colored line is the 50\% contour of the model colors and the thin transparent line of the same color and style is the 2\% contour. The dashed rectangle encloses 90\% of the observed clumps and defines the region used for the percentages, which give the fraction of models falling within it. Its limits change with redshift, taking values of
$\mathrm{F125W}-\mathrm{F160W}\in[-0.95,\,0.64]$, $[-1.34,\,0.97]$, and $[-0.98,\,0.95]$, and $\mathrm{F435W}-\mathrm{F775W}\in[-0.20,\,1.93]$, $[-0.64,\,2.21]$, and $[-0.18,\,2.46]$, in order of increasing redshift.
Under Set~1 the models are redder than the clumps; agreement improves with the flexible dust law and exponential $\hat{\tau}_V$ prior and saturates for Sets~3--5.}

\label{fig:modelcolor}
\end{figure*}

Set~1 traces the observed clump colors least well of all five sets, with only $46$--$68\%$ of models inside the region (Figure~\ref{fig:modelcolor}). This is reflected in the Bayesian evidence, which prefers Set~5 over Set~1 with median $2\ln(\mathrm{BF}_{51})=+3.8$ for the integrated galaxies, $+2.7$ for the diffuse light, and $+2.8$ for the clumps.

\subsection{Set 2: A Flexible Attenuation Law}

A single fixed curve cannot capture the diversity of attenuation laws now measured in star-forming galaxies, whose slopes flatten systematically with increasing optical depth and stellar mass \citep{salim_dust_2020,nagaraj2022,shivaei25}. In this set, the attenuation curve is allowed to vary. We adopt the two-component model of \citet{2000ApJ...539..718C}, which separates dust in the stellar birth clouds (BC) from that in the diffuse ISM, and tie the diffuse-ISM slope to its $V$-band optical depth following \citet[][their Eq.~10]{chevallard2013insights}, while the birth cloud slope is held fixed. 

We track the ISM fraction of the total effective optical depth,
\begin{equation}
\mu \equiv \frac{\hat{\tau}_V^{\mathrm{ISM}}}
{\hat{\tau}_V^{\mathrm{BC}} + \hat{\tau}_V^{\mathrm{ISM}}}\,,
\end{equation}
so that $\hat{\tau}_V^{\mathrm{eff}}=\hat{\tau}_V^{\mathrm{BC}}+\hat{\tau}_V^{\mathrm{ISM}}$. Physically, this makes birth-cloud dust dominate the reddening of the youngest stars while the diffuse ISM sets the slope seen by the older population. Thus, a single galaxy's effective curve steepens or flattens according to its mixture of the two components, rather than being fixed a priori. Because both components can contribute, we widen the range on $\hat{\tau}_V^{\mathrm{eff}}$ to $\hat{\tau}_V^{\mathrm{eff}}\in[0,6]$, following \citet{de2025improved}.

Allowing the curve to vary markedly improves the agreement between observed and model colors (Figure~\ref{fig:modelcolor}), raising the fraction of models that trace the clumps to $68$--$83\%$. Set~5 remains slightly preferred over Set~2 (Figure~\ref{fig:bayes}).

\subsection{Set 3: An Exponential Prior on Dust Attenuation}

\begin{figure*}[t!]
  \centering
  \includegraphics[width=\textwidth]{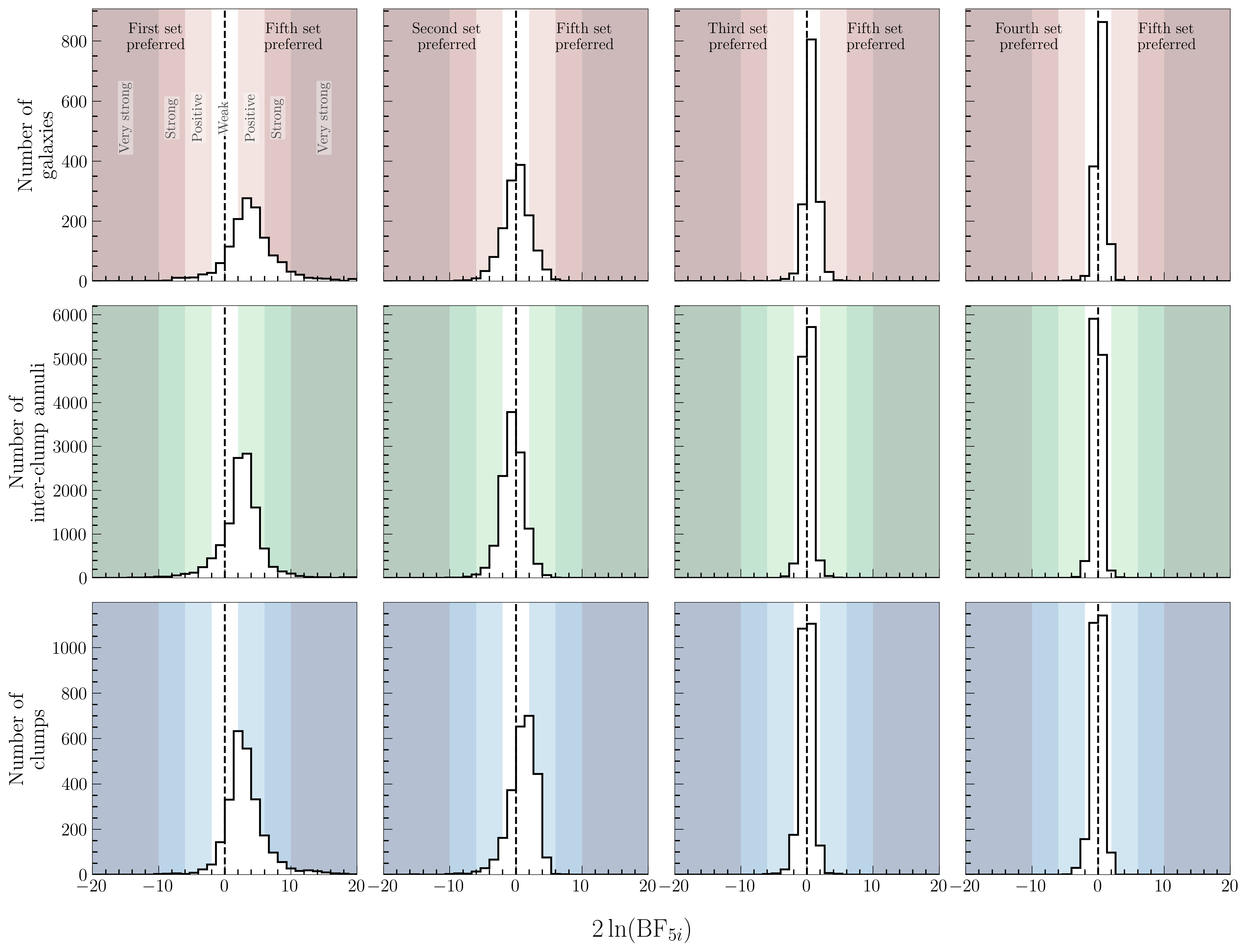}
  \caption{Bayesian-evidence comparison of the five prior sets, for the integrated light of the host galaxies (top row), the diffuse inter-clump annuli (middle row), and the clumps (bottom row). Each panel shows the distribution of $2\ln(\mathrm{BF}_{5i})$ for $i=1$--$4$, left to right (Section \ref{sec:priors}). Shaded bands mark the \citet{kass1995bayes} thresholds for $|2\ln(\mathrm{BF}_{5i})|$ and are labeled in the upper left panel. In all cases, Set~5 is preferred over Set~1, with median $2\ln(\mathrm{BF}_{51})=+3.8$,$+2.7$, and $+2.8$ respectively. There is little to no preference between the second through fourth sets and the fifth.}
  \label{fig:bayes}
\end{figure*}

A uniform prior on $\hat{\tau}_V$ treats dust-free and heavily obscured solutions as equally likely. However, galaxies with little dust are more common than galaxies with a lot of dust. Spectroscopic observations of nearby galaxies find that the distribution of $A_V$ is approximately exponential \citep{brinchmann2004physical}. We therefore adopt $P(\hat{\tau}_V)\propto e^{-\hat{\tau}_V}$. This holds at the redshifts studied here as well, because both the correlation between stellar mass and dust and the shape of the galaxy stellar mass function change little over this range \citep[e.g.,][]{dominguez2013dust,shapley2023jwst,maheson2024}. Following \citet{de2025improved}, we also extend the diffuse-ISM fraction to $\mu\in[0.1,1.0]$. With the exponential prior, the model colors closely overlap those of the observed clumps (Figure~\ref{fig:modelcolor}; $74$--$86\%$). The Bayesian evidence now no longer distinguishes Set~3 relative to Set~5 (Figure~\ref{fig:bayes}).

\subsection{Set 4: A Gaussian Prior on the Star-formation Timescale}

A uniform prior on the logarithm of the star-formation timescale implicitly favors rising or roughly constant histories, which can bias the inferred ages and masses of young systems \citep[e.g.,][]{leja2019,lower2020,suess22}. Set~4 replaces it with a broad
Gaussian, $\log_{10}(\tau/\mathrm{yr})\sim\mathcal{N}(9.0,\,1.0^2)$, which gently prefers the extended, Gyr-scale histories that have been measured for massive galaxies at $z\sim1$--2 with both parametric and non-parametric reconstructions \citep{pacifici2016evolution,iyer2019nonparametric}. It also remains wide enough that well-constrained clumps stay likelihood-dominated. The agreement between the model and observed colors increases further, to $80$--$89\%$ (Figure~\ref{fig:modelcolor}). The Bayesian evidence does not distinguish Set~4 from Set~5 either (Figure~\ref{fig:bayes}).

\subsection{Set 5: Gaussian Priors on Age and Metallicity}

Set~5 extends the same reasoning to the maximum stellar age and the metallicity, replacing their uniform priors with broad Gaussians in log space: $\log_{10}(\mathrm{Age}/\mathrm{yr})\sim\mathcal{N}(9.0,\,1.0^2)$ and $\log_{10}(Z_\star/Z_\odot)\sim\mathcal{N}(-0.6,\,0.8^2)$. In large low- and intermediate-redshift samples, stellar ages and metallicities are closer to log-normal than uniform \citep{gallazzi2005ages,gallazzi2014charting}, and the mass--metallicity relation places most star-forming galaxies at $z\lesssim2$ near sub-solar to solar abundance \citep{2019A&ARv..27....3M}. As in Set~4, these priors are only weakly informative. Their widths ($1.0$ and $0.8$~dex) are comparable to the allowed parameter ranges, so they affect the posterior mainly where the photometry itself provides little constraint. The color agreement is similar to Set~4 (Figure~\ref{fig:modelcolor}; $78$--$89\%$).

\begin{figure*}[t!]
\centering
\includegraphics[width=\textwidth]{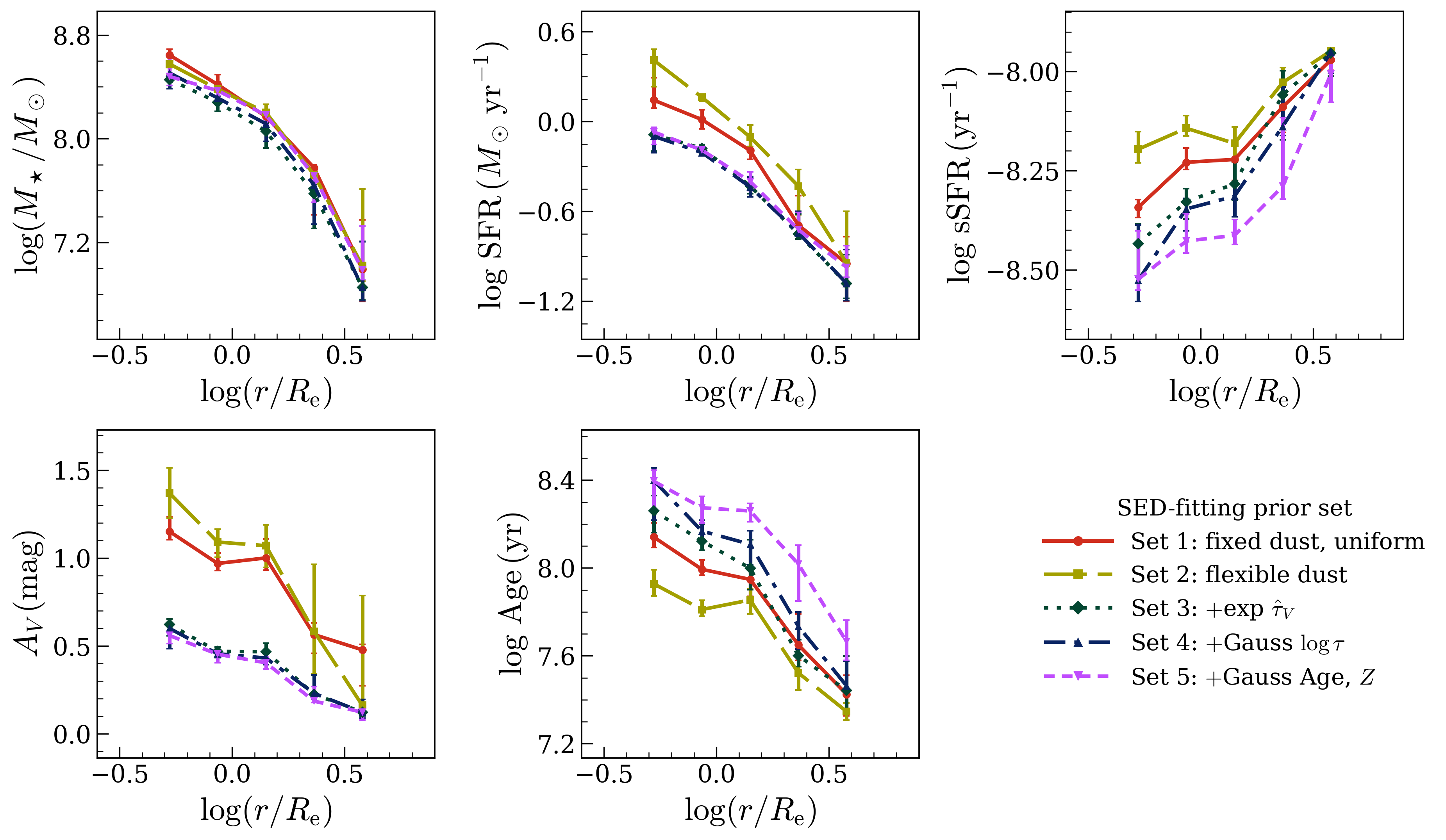}
\caption{Median radial profiles of clump properties under the five SED-fitting prior sets, for clumps in a representative bin in redshift and host stellar mass, $1\le z<2$ and $9.8\le\log(M_\star/M_\odot)<10.6$. Each panel shows one property versus galactocentric radius $\log(r/R_{\rm e})$. Median properties as a function of radius are shown as points connected by lines, one for each set of assumptions. Errors on the medians are obtained via bootstrapping. 
\label{fig:clump_prop_overlay}}
\end{figure*}

\subsection{Radial Trends of Clump Properties across the Sets of Priors}
\label{sec:clumpprops}
Figure~\ref{fig:clump_prop_overlay} shows how the radial trends of clump properties change among the five prior sets, for one representative bin in redshift ($1\le z<2$) and host stellar mass ($9.8\le\log(M_\star^{\rm host}/M_\odot)<10.6$). Each property is binned in radius and running medians are shown with bootstrap errors. The slopes $\beta$ and intercepts $\alpha$ quoted below are from a Markov Chain Monte Carlo (MCMC) linear fit of each property against $\log(r/R_{\rm e})$ for the individual clumps, with $1\sigma$ uncertainties from the posteriors.

\emph{Dust attenuation.}
Under the first and second Sets, $A_V$ is $\sim1.3$~mag at the smallest radii and declines by $\sim1$~mag across the radial range shown ($\alpha\simeq1.0$, $\beta\simeq-0.8$). Sets~3--5 lower $A_V$ by $\sim0.7$~mag at the smallest radii, with the offset shrinking toward larger radii, so the profile is both lower and flatter ($\alpha\simeq0.4$, $\beta\simeq-0.2$).
The change occurs in Set~3 and persists in Sets~4 and 5. A uniform prior gives equal weight to dust-free and heavily obscured models, whereas the exponential prior favors low-attenuation solutions.

\emph{Specific star-formation rate (sSFR, SFR/stellar mass) and age.} 
The age profiles change in the opposite way. Under the first and second sets, $\log(\mathrm{Age/yr})$ is $\simeq8.0$ at the smallest radii and declines by $\sim0.6$~dex across the radial range shown ($\alpha\simeq7.9$, $\beta\simeq-0.7$). Under Sets~3--5, clumps are $\sim0.3$~dex older at the smallest radii and the gradient is steeper ($\beta\simeq-1.0$ in Set~3). This is largely due to the changes in Set~3, which result in less dust in the central regions. Due to the age--dust degeneracy \citep[e.g.,][]{conroy2013,nagaraj2022,qin2022}, clumps are measured to be older in the centers in the later sets, resulting in steeper age gradients. The Gaussian age prior of Set~5 raises the ages at large radii, moderating the slope to $\beta\simeq-0.8$ ($\alpha\simeq8.4$). The sSFR gradients mirror the ages, steepening from $\beta\simeq0.3$ to $0.8$.

\emph{Stellar mass and SFR.} These profiles vary little between the sets. Under the first and second sets, the clump stellar mass declines by $\sim1.6$~dex across the radial range shown ($\beta\simeq-1.4$), and Sets~3--5 give the same gradient to within $0.1$, with a normalization spread of $\sim0.1$~dex. The SFR profiles under Sets~3--5 are $\sim0.3$~dex lower at the smallest radii and flatten only modestly ($\beta$ from $\simeq-1.2$ to $-0.8$). Both quantities are set mainly by the overall luminosity and continuum shape, which the priors leave unchanged.

Because the age gradient is precisely the quantity we use to distinguish long-lived, inward-migrating clumps from short-lived ones (Section~\ref{sec:agegrad}), these prior dependencies must be accounted for before clump ages can be read as a probe of migration.

\begin{figure*}[t!]
  \centering
  \includegraphics[width=\textwidth]{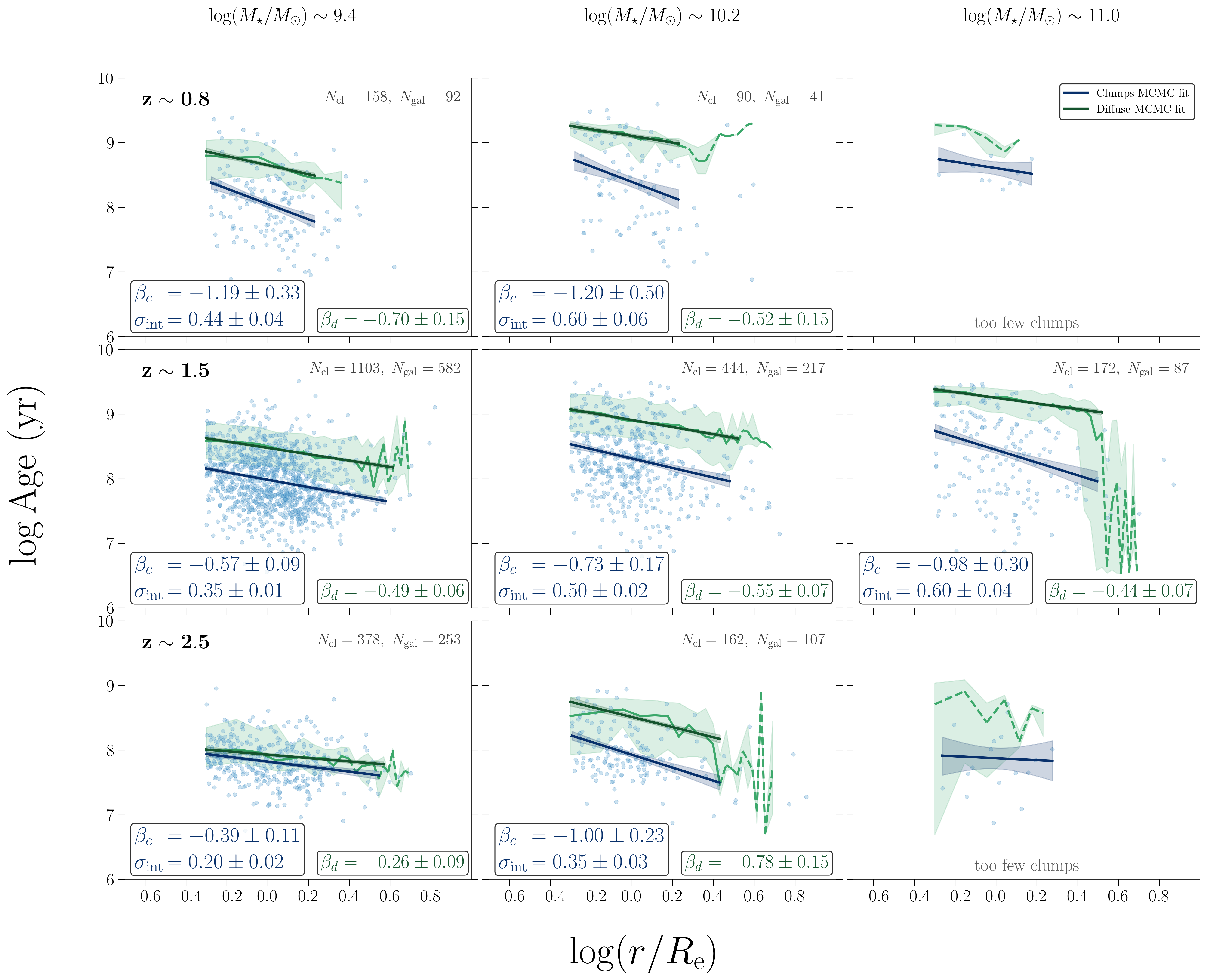}
   \caption{Radial age gradients of the clumps under the fiducial priors (Set~5), in bins of redshift (rows; $z\sim0.8$, $1.5$, $2.5$) and host stellar mass (columns). Blue points are individual clumps; the dark blue line and band are the MCMC fit of Equation~\ref{eq:agegrad} to the clumps (median and $16$--$84$th percentile envelope), restricted to the radial range over which the diffuse profile is fitted. The green curve is the median age profile of the diffuse light, dashed where fewer than five galaxies contribute, with its $16$--$84$th percentile envelope shaded; the dark green line is the corresponding fit. Boxes give the clump slope $\beta_c$, the intrinsic scatter $\sigma_{\rm int}$, and the diffuse slope $\beta_d$. The highest-mass panels at $z\sim0.8$ and $z\sim2.5$ contain too few clumps to fit. 
   Clumps are older toward the center in every fitted panel, and are younger than the diffuse light at fixed radius. Their gradients are steeper than those of the diffuse light in every panel, but by less than $2\sigma$.}

  \label{fig:agegrid}
\end{figure*}


\section{Clump Age Gradients}
\label{sec:agegrad}

\begin{figure*}[t!]
  \centering
  \includegraphics[width=\textwidth]{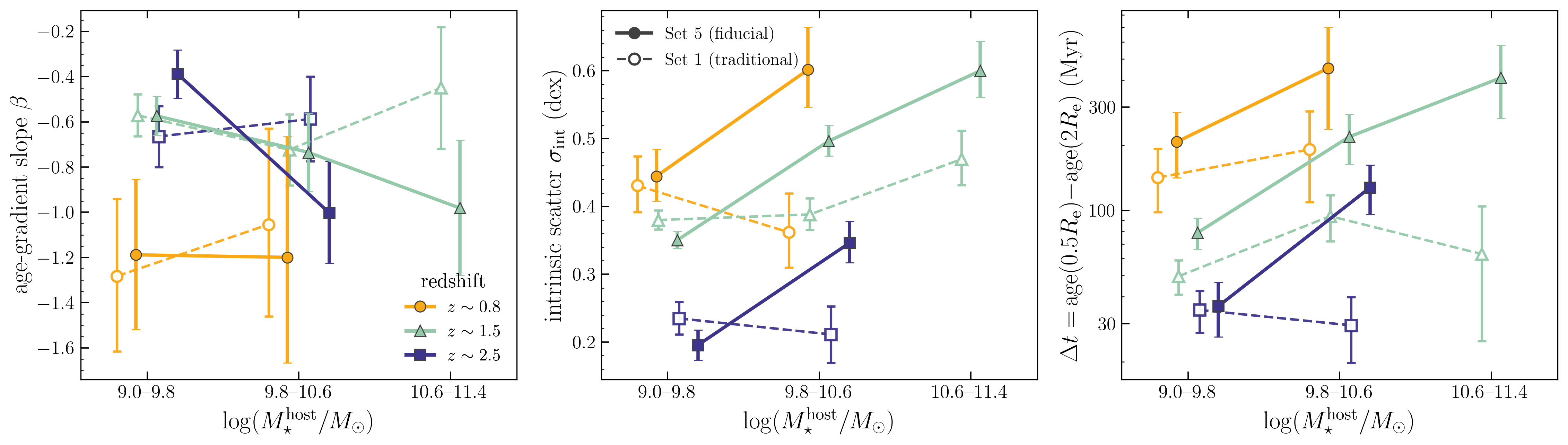}
  \caption{Age-gradient slope $\beta$ (left), intrinsic scatter
  $\sigma_{\rm int}$ (middle), and the inner-to-outer age difference $\Delta t=\mathrm{age}(0.5R_{\rm e})-\mathrm{age}(2R_{\rm e})$ (right) as a function of host stellar mass. Marker shape and color denote redshift, with circles for $z\sim0.8$, triangles for $z\sim1.5$, and squares for $z\sim2.5$. The prior set is given by the fill and line style. Open markers and dashed lines show the traditional priors (Set~1), and filled markers and solid lines show the fiducial priors (Set~5). Panels with too few clumps are omitted, so the highest-mass point appears only at $z\sim1.5$. Under Set~5 the intrinsic scatter and the inner-to-outer age difference increase with host mass in every redshift bin, and the gradients are steeper in the most massive hosts at $z\sim1.5$ and $z\sim2.5$. Under Set~1 none of these trends is present. }

  \label{fig:agecom}
\end{figure*}

Having shown that the inferred clump ages and their radial profiles depend on the SED-fitting priors (Section~\ref{sec:clumpprops}) and adopted Set~5 as our fiducial set (Section~\ref{sec:fivesets}), we now measure the radial age gradients of the clumps and their dependence on redshift and host stellar mass. A negative age gradient, i.e., with decreasing radius, clumps have older ages, is the signature expected if clumps form in the disk, survive stellar feedback, and migrate inward while aging. On the other hand, a flat gradient, i.e., roughly constant age at all radii, is expected if clumps are short-lived and disrupt before migrating \citep{schreiber2011constraints,guo2018clumpy}. Throughout this section, we contrast the improved priors (Set~5) with the traditional assumptions (Set~1) to isolate the effect of the modeling choices. A physical interpretation is given in Section~\ref{sec:discussion}. The fits are shown in Figure~\ref{fig:agegrid} and the resulting slopes, scatters, and inner-to-outer age differences as a function of host mass are collected in Figure~\ref{fig:agecom}.

\subsection{Fitting the Gradients}
\label{sec:agefit}

We split the clumps into three bins of redshift and three bins of host stellar mass. The highest-mass bin contains too few clumps to constrain a gradient at $z<1$ and $z>2$, so those two bins are excluded. In each bin, the age gradient of the clumps is given by

\begin{equation}
  \log\!\left(\mathrm{Age}/\mathrm{yr}\right)(r) = \alpha + \beta\,
  \bigl[\log(r/R_{\rm e}) - x_0\bigr],
  \label{eq:agegrad}
\end{equation}
where $r$ is the projected galactocentric distance, $R_{\rm e}$ the host effective radius, and $x_0=0.1$ a fixed pivot chosen near the median clump radius so that $\alpha$ and $\beta$ are close to uncorrelated. The ages of clumps here are taken to be the mass-weighted ones. Following \citet{vanderwel2014}, \citet{nedkova2021}, and \citet{ward2024}, we solve simultaneously for the intercept $\alpha$, the slope $\beta$, and an intrinsic scatter $\sigma_{\rm int}$, treating the scatter as log-normal, i.e.\ Gaussian in $\log\mathrm{Age}$. The intrinsic scatter is added in quadrature to the uncertainty $e_i$ on each clump's age (half its $16$--$84$th posterior range), giving an effective per-clump variance
\begin{equation}
  \sigma_{{\rm eff},i}^2 = \sigma_{\rm int}^2 + e_i^2 .
  \label{eq:sigeff}
\end{equation}

To limit the influence of individual discrepant ages we adopt the component mixture likelihood devised by \citet{vanderwel2014} and further developed by \citet{ward2024}. With probability $P_{\rm out}$, the probability that a clump is an outlier in the log-normal distribution, a clump is drawn instead from a broader component of variance

\begin{equation}
  \sigma_{{\rm mis},i}^2 = C^2 + e_i^2 ,
  \label{eq:sigmis}
\end{equation}
so that the log-likelihood is
\begin{equation}
  \begin{split}
    \ln\mathcal{L} = \sum_i \ln\Big[
      &(1-P_{\rm out})\,
      \mathcal{N}\!\left(\Delta_i;\, 0,\,\sigma_{{\rm eff},i}^2\right) \\
      &+ P_{\rm out}\,
      \mathcal{N}\!\left(\Delta_i;\, 0,\,\sigma_{{\rm mis},i}^2\right)
    \Big],
  \end{split}
  \label{eq:like}
\end{equation}
where $\Delta_i = \log\mathrm{Age}_i - \alpha - \beta\,[\log(r/R_{\rm e})_i - x_0]$ is the residual of clump $i$ from the relation and $\mathcal{N}(\Delta;\,0,\sigma^2)$ denotes a Gaussian of mean zero and variance $\sigma^2$ evaluated at $\Delta$. The term $C$ accounts for misclassification, the probability of classifying a source that is not a clump as a clump.
We fix $P_{\rm out}=0.05$ and $C=0.10$ rather than fitting them, following \citet{ward2024}. Since these values are fixed during the fit, we tested their effect by refitting every panel with $(P_{\rm out},C)=(0.05,0.05)$, $(0.05,0.10)$, $(0.05,0.20)$, $(0.10,0.10)$, and $(0.10,0.20)$, and comparing each to a fit with the mixture switched off ($P_{\rm out}=C=0$). The largest change in $\beta$ in any panel, for any of these choices, is $0.04$, below the smallest slope uncertainty in our fits ($0.09$), so the results below do not depend on the treatment of outliers and misclassified clumps.
 
We sample the posterior with the MCMC sampler \textsc{emcee} \citep{foreman2013emcee}, using $50$ walkers advanced for $11{,}000$ steps and discarding the first $1{,}000$ as burn-in, with uniform priors on all three parameters ($6<\alpha<10$, $-2<\beta<2$, $0<\sigma_{\rm int}<5$). For each parameter, its best-fit value is taken to be the median of the posterior distribution and its uncertainty half the $16$--$84$th percentile range. The slope, $\beta$, represents the steepness of the age gradient ($\beta<0$: older clumps inward) and $\sigma_{\rm int}$ the clump-to-clump dispersion in age at fixed radius that is not accounted for by the measurement errors.
 
For the diffuse inter-clump light we fit the same relation (Equation~\ref{eq:agegrad}) to the median age profile of the host galaxies (Section~\ref{sec:diffuse}), binned in galactocentric radius in units of $R_{\rm e}$ with a bin width of $0.2\,R_{\rm e}$. In each bin, the standard error on the median is taken to be the uncertainty. Bins that have fewer than five galaxies contributing are omitted from the fit.

In each bin in redshift and host stellar mass, the clump age gradient is fit over the same radial range as the diffuse profile. Clumps outside of this range are not used in the fit. This is done because the clumps are generally found at larger radii than the best-sampled portions of the diffuse profiles. Differences in the range in radius sampled could lead to systematic differences between the slopes of the clump age gradients, $\beta_c$, and those of the diffuse profiles, $\beta_d$. 

We also compute the inner-to-outer age difference introduced by \citet[][their Section~5.3]{guo2018clumpy}
\begin{equation}
  \Delta t = \mathrm{age}(0.5R_{\rm e}) - \mathrm{age}(2R_{\rm e}),
  \label{eq:deltat}
\end{equation}
which is the age at a representative inner radius ($r/R_{\rm e}=0.5$) minus that at a representative outer radius ($r/R_{\rm e}=2$). The
inner radius is set by the inner clump selection limit (Section~\ref{sec:identify}), while the outer one corresponds to the approximate edge of the host galaxy, since most of the light in star-forming galaxies is found within about 2$R_{\rm e}$, for an exponential ($n=1$) disk.
We evaluate the linear fit (Equation~\ref{eq:agegrad}) at these radii and take the difference of the resulting ages. For the uncertainty, we propagate the full posterior on $\alpha$ and $\beta$ so that the covariance is included.

\subsection{Clumps Are Older toward the Center}
\label{sec:ageresults1}

Under the fiducial priors, the clumps show negative age gradients in all seven bins where fits are performed. As radius decreases, clumps are older, in qualitative agreement with earlier measurements \citep{schreiber2011constraints,guo2018clumpy,martin2023uv}. The slopes range from $\beta_c=-0.39$ to $-1.20$, and are inconsistent with zero at $\geq3\sigma$ in six of the seven bins.
 
The diffuse inter-clump light of the same galaxies also shows a negative age gradient, with $\beta_d$ between $-0.26$ and $-0.79$. In each bin, the age gradient of the clumps is steeper than that of the diffuse light. However, in no individual bin is the difference significant. The most significant difference is only $1.8\sigma$ ($z\sim1.5$ and $\log(M_\star/M_\odot)\sim11$).
In the bin with the most clumps ($N=1103$ at $z\sim1.5$ and $\log(M_\star/M_\odot)\sim9.4$), $\beta_c$ is constrained to within $15\%$, whereas in the bin with the fewest ($N=90$ at $z\sim0.8$ and $\log(M_\star/M_\odot)\sim10.2$) the relative error is $\sim40\%$. A larger sample of clumps would be needed to measure the difference between the clump and diffuse gradients robustly, which is beyond the scope of this work.

At fixed radius the clumps are younger than the diffuse light in every panel (Figure~\ref{fig:agegrid}), typically by $\sim0.6$~dex. This is expected given the selection, as clumps are identified as UV-bright, and hence star-forming knots, and are younger than the surrounding disk.

\subsection{The Age Gradient Depends on Host Mass under the Improved Priors}
\label{sec:ageresults2}

Our main result concerns how the gradient depends on host stellar mass, and how that dependence changes with the SED-fitting assumptions (Figure~\ref{fig:agecom}).

Under Set~5, the age gradients steepen with host mass (Figure~\ref{fig:agecom}, left). The steepening is strongest at $z\sim2.5$, where $\beta$ changes from $-0.39$ in the lowest-mass bin to $-1.00$ in the highest. At $z\sim1.5$ it is weaker, from $-0.57$ to $-0.98$, and at $z\sim0.8$ the two mass bins are indistinguishable. Under Set~1 no such trend is present, and the slopes are consistent with a constant value across the mass range in every redshift bin. The two sets agree at low host mass, where both give $\beta=-0.57$ at $z\sim1.5$, and differ by $0.4$--$0.5$ in the highest-mass bins.

The intrinsic scatter shows the same mass dependence (Figure~\ref{fig:agecom}, middle). 
In each redshift bin, $\sigma_{\rm int}$ increases by $0.15$--$0.25$~dex from the lowest to the highest masses.
Under Set~1, the scatter shows no such increase, and in fact decreases with mass at $z\sim0.8$ and $z\sim2.5$.

The same behavior is seen in the inner-to-outer age difference (Figure~\ref{fig:agecom}, right). Under Set~5, $\Delta t$ increases with host mass in every redshift bin, by factors of two to five. Under Set~1, $\Delta t$ shows no systematic increase with mass.

The two sets diverge at high host mass because clumps in more massive hosts are dustier. At $z\sim1.5$, the median clump $A_V$ rises from $0.15$ mag in the lowest-mass bin to $0.52$ in the highest under Set~5, and Set~1 gives systematically higher values, from $0.47$ to $1.20$. Because dust reddening and older stellar ages produce similar broadband colors, the higher attenuation inferred under Set~1 is compensated with younger ages. This is largest where the dust is greatest, in the centers of massive hosts, so ages are younger there and thus gradients are flatter under Set~1.

The diffuse inter-clump light changes with the priors in the same way, but its mass dependence is weaker than that of the clumps. Under Set~1 the inter-clump age gradients are consistent with zero in four of the seven bins, while under Set~5 the same galaxies give $\beta_d = -0.4$ to $-0.8$ throughout. The diffuse gradients show no steepening with host mass except at $z\sim2.5$
(Figure~\ref{fig:agegrid}). This is likely due to a combination of the small number of host galaxies per bin and the varying rest-frame wavelength range with redshift.


\section{Discussion}
\label{sec:discussion}

Under the improved priors (Set~5), the clump age gradient steepens with host stellar mass and the clump-to-clump age scatter at fixed radius increases, whereas under the traditional priors (Set~1) neither does (Section~\ref{sec:agegrad}). A negative age gradient (older clumps toward the center), together with its dependence on host mass, can have three broad explanations. Two are physical. Long-lived clumps may \emph{migrate} inward as they age or disks may assemble \emph{inside-out}, with the clumps tracing the radial age structure of the disk. Both produce older ages toward the center \citep{schreiber2011constraints,wuyts2012smooth,guo2018clumpy}. The third explanation is artificial. Light from the underlying disk could contaminate the clump photometry and produce the same signature. We consider each in turn.

In the migration picture, clumps form in the gas-rich disk, survive stellar feedback, and spiral inward over a few orbital times, aging as they go and contributing to bulge growth. Whether a clump survives depends on its mass and density. Only the more massive, denser clumps resist feedback long enough to migrate, while low-mass clumps are disrupted within a dynamical time \citep{krumholz2010,bournaud2014,mandelker2017giant,dekel2022}, of order $50$~Myr in the massive high-redshift disks modeled by \citet{dekel_formation_2009}.

Clump masses are set by the Toomre scale and are a few percent of the disk mass \citep{dekel_formation_2009}. Therefore, more massive, gas-rich disks form more massive clumps, and the long-lived, migrating population is
expected to be more prominent in massive hosts. \citet{ginzburg2021} tested this. Clumps were classified by longevity in the VELA cosmological simulations and a neural network was trained on mock \HST images and applied to CANDELS/GOODS-South and GOODS-North. Long-lived clumps are more massive than short-lived ones by $\sim0.5$~dex, lie closer to the galaxy center, and reside preferentially in high-mass galaxies. This scenario is therefore consistent with our observation that the age gradient steepens with host mass. It is also consistent with our better-constrained result, the increase in intrinsic scatter with host mass. Under the migration scenario, low-mass hosts are dominated by a single young population of clumps, whereas more massive hosts contain a mix of young and old clumps, the latter having migrated. Therefore, the dispersion at fixed radius should increase with host mass, which we observe.

Alternatively, the same trends can arise without any net clump migration. If disks assemble inside-out, the inner disk is older \citep{jain2024,shen2024}. Clumps are transient sites of star formation superposed on the disk, so the clumps themselves would also form inside-out, those at small radii forming earlier, on average, than those at large radii. The clump population would then mimic the age gradient of its host without any clump moving inward. \citet{genel2012} recovered older clumps at smaller radii in simulations in which clumps are short-lived, and attributed this to the inside-out formation of the disk rather than migration. In this picture, the host-mass dependence reflects the more evolved, more centrally concentrated old stellar populations of massive galaxies.

The increase in scatter with host mass can also be explained in this picture. Host galaxies are selected to be star forming at all masses, so young stellar populations are present in every host. In more massive hosts the underlying disk is older, while star formation continues throughout. The contrast between the older and the younger populations therefore widens with host mass, and the dispersion in clump age at fixed radius should increase with host mass, which is what we measure. The intrinsic scatter does not distinguish this picture from migration.

A more varied local star-formation history could also produce a larger age dispersion at fixed radius, independent of either picture. Star formation, however, becomes smoother rather than burstier with increasing stellar mass at these redshifts.
Galaxies below $\sim10^{9}\,M_\odot$ at $0.4<z<1$ have bursty histories inferred from their H$\beta$-to-FUV ratios, while more massive galaxies form stars more steadily \citep{guo2016bursty}. Spatially resolved UV-to-H$\alpha$ measurements at $z\sim1$ recover the same dependence on the stellar mass at every radius, with elevated burstiness confined to the outskirts ($R/R_{\rm e}>1.5$) in galaxies above $\sim10^{9.5}\,M_\odot$ \citep{mehta2023}. Bursty star formation should therefore produce an age dispersion that decreases with host mass, which is the opposite of what we measure. The internal color dispersion of galaxies at $z\sim2$ does peak over $10<\log(M_\star/M_\odot)<11$, in disk-dominated systems with small bulges \citep{boada2015}, which would match our trend. That measurement is sensitive to variations in both age and dust, however, and peaks in the mass range where galaxies are dustiest, so it does not establish that the age dispersion itself increases with mass.

A third possibility is that the clump age gradients arise from contamination by disk stars. At small galactocentric radii, the diffuse light is brighter and older, so disk light entering the clump apertures would bias the inferred ages older toward the center and produce a negative gradient, even if clumps of all ages were distributed uniformly with radius. \citet{buck2017} recovered such gradients in simulations in which clumps are short-lived and do not migrate, and attributed them to disk stars included in the clump measurements. Those measurements did not subtract the local diffuse light, which removes the contribution of disk stars.
In this work, clump photometry includes a local diffuse-light subtraction (Section~\ref{sec:clumpapt}), following the configuration preferred by \citet{guo2018clumpy}.

The two physical pictures remain. Clump gradients are steeper than the diffuse ones in every bin, which is expected under migration, but no individual difference exceeds $1.8\sigma$, so we cannot distinguish the two scenarios with the present data.

Our new result is that the mass dependence shows up only under the physically motivated priors. Under the traditional fixed-dust, uniform priors, the age--dust degeneracy flattens the high-mass gradients (Section~\ref{sec:clumpprops}) and erases the trend. This could explain why previous clump studies, which generally adopted such priors, have reached conflicting conclusions about clump age gradients, and it suggests that clump ages must be interpreted cautiously. 
Both pictures predict clumps that are older toward the center. Separating them requires measuring the difference between the clump and diffuse gradients, $\beta_c-\beta_d$, more precisely than we achieve here. A larger clump sample would do this directly. 
Spatially resolved spectroscopy of both the clumps and the inter-clump light, at matched galactocentric radii, would also help, by constraining the dust toward each clump from the Balmer decrement rather than from the continuum fit. Either way, our results establish that clumps evolve differently in low- and high-mass galaxies, a difference that only becomes visible once the SED-fitting assumptions are made physically motivated.


\section{Summary}
\label{sec:conclusions}

We have measured the radial age gradients of star-forming clumps in CANDELS/GOODS-South over $0.5\le z\le3$, and quantified how those gradients, and their dependence on host stellar mass, respond to variations in the assumptions made when fitting clump spectral energy distributions. Starting from a sample of $2{,}541$ clumps in $1{,}397$ host galaxies, we fit every clump and the diffuse inter-clump light of its host with \textsc{beagle} under five sets of priors. These follow the sequence developed by \citet{de2025improved} for the radial and integrated SED fits of galaxies, which we adopt here for clumps and for the diffuse light of
their hosts. Each set differs from the one before by a single change. Set~1 uses the assumptions conventional in clump studies, assuming a fixed \citet{calzetti1994dust} attenuation curve and uniform priors on every fitted parameter. Set~2 replaces the fixed curve with a flexible two-component law
whose slope varies with optical depth. Set~3 adds an exponentially declining prior on the $V$-band optical depth. Set~4 replaces the uniform prior on the star-formation timescale with a broad Gaussian, and Set~5 does the same for the stellar age and metallicity. Our main results are as follows.

\begin{enumerate}

\item The physically motivated priors reproduce the observed clump colors better than the traditional assumptions. In a prior-predictive check, the fraction of model clumps whose colors fall within the region enclosing $90\%$ of the observed clumps rises from $46$--$68\%$ under Set~1 to $\sim74$--$89\%$ once a flexible dust law and an exponential $\hat{\tau}_V$ prior are adopted (Sets~3--5; Figure~\ref{fig:modelcolor}).

\item The inferred clump properties as a function of radius change substantially when varying the priors. While stellar-mass and SFR gradients show few changes, $A_V$, sSFR, and age gradients change in both normalization and slope as priors are updated. The most significant change occurs in Set 3, where the exponential attenuation prior lowers the central $A_V$ and, in compensation, steepens the age gradient, which is then regularized by the Gaussian age prior of Set~5 (Section~\ref{sec:clumpprops}). Clump age gradients therefore exhibit a strong dependence on the priors adopted for dust attenuation.

\item The Bayesian evidence prefers the improved priors over the traditional ones, but cannot distinguish among the physically motivated sets (Sets~2--5 are statistically comparable). We adopt Set~5 as our fiducial prescription on the independent physical grounds established by \citet{de2025improved}, whose improved priors yielded SFR and $A_V$ profiles consistent with spectroscopy and with expectations of $A_V$ profiles as a function of galaxy inclination (Section~\ref{sec:fivesets}).

\item Under the fiducial priors, the clumps show negative age gradients in every well-sampled bin, with clumps older toward the host center. When measured over the same range in radius as the diffuse inter-clump light, the clump gradients are steeper than those of their hosts, but by less than $2\sigma$ in every bin (Section~\ref{sec:ageresults1}).

\item Under the improved priors, the scatter in clump age at fixed radius and the inner-to-outer age difference both increase with host stellar mass in all three redshift bins. The age gradient steepens with host mass at $z\sim1.5$ and $z\sim2.5$, with $\beta$ changing from $-0.57$ to $-0.98$ and from $-0.39$ to $-1.00$ between the lowest- and highest-mass bins. Under the traditional priors none of these trends is present (Figure~\ref{fig:agecom}). This host-mass dependence appears only once we use improved assumptions, which offers an explanation for the conflicting age gradients reported in earlier clump studies.

\item The mass-dependent gradient and its scatter are consistent with two scenarios that cannot be separated with the present data: the inward migration of long-lived clumps, whose survival scales with clump mass and is therefore more effective in massive hosts, and inside-out disk formation traced by the clumps. In either case, our results establish that clumps evolve differently in low- and high-mass galaxies (Section~\ref{sec:discussion}).

\end{enumerate}

Distinguishing these scenarios will require measuring the difference between the clump and diffuse age gradients in a larger sample, together with spatially resolved spectroscopy of both components. More broadly, our results show that conclusions about clump evolution drawn from broadband SED fitting depend sensitively on the adopted priors.

\begin{acknowledgments}

N.S. is grateful to the late Joel R. Primack for his encouragement and for discussing this work with her at the 2025 Santa Cruz Galaxy Workshop. N.S. thanks V. Estrada-Carpenter, K. Iyer, and Z. Sattari for helpful discussions. We thank S. Charlot for advice on SED fitting and running the BEAGLE code and comments on a draft of this paper.

R.A.W. acknowledges support from NASA \JWST Interdisciplinary Scientist grants NAG5-12460, NNX14AN10G, and 80NSSC18K0200 from GSFC.

All of the \HST data used in this paper can be found in the MAST archive:
\dataset[10.17909/T94S3X]{http://dx.doi.org/10.17909/T94S3X} (CANDELS) and
\dataset[10.17909/8s31-f778]{http://dx.doi.org/10.17909/8s31-f778} (UVCANDELS).

This work was conducted using computational resources at the Advanced Research Computing at Hopkins (ARCH) core facility (rockfish.jhu.edu), which is supported by the National Science Foundation (NSF) grant No. OAC 1920103.

\software{astropy \citep{2013A&A...558A..33A,2018AJ....156..123A,2022ApJ...935..167A},
          BEAGLE \citep{chevallard2016modelling},
          MultiNest \citep{feroz2009multinest},
          emcee \citep{foreman2013emcee},
          matplotlib \citep{4160265},
          numpy \citep{harris2020array},
          pandas \citep{mckinney2010},
          photutils \citep{2020zndo...4044744B,2023zndo...7804137B},
          scipy \citep{2020NatMe..17..261V}}

\end{acknowledgments}

\bibliography{bib,references}
\bibliographystyle{aasjournalv7}

\end{document}